\documentclass{article}

\usepackage[english]{babel}
\usepackage{textcomp}
\DeclareUnicodeCharacter{2212}{\textminus}
\usepackage{titlesec}
\usepackage{authblk} 

\usepackage{makecell}
\titleformat{\paragraph}
{\normalfont\normalsize}{\theparagraph}{1em}{}
\titlespacing*{\paragraph}
{0pt}{3.25ex plus 1ex minus .2ex}{1.5ex plus .2ex}

\usepackage[letterpaper,top=2cm,bottom=2cm,left=3cm,right=3cm,marginparwidth=1.75cm]{geometry}

\usepackage{amsmath}
\usepackage{threeparttable}
\usepackage{booktabs}
\usepackage{graphicx}
\usepackage[colorlinks=true, allcolors=blue]{hyperref}

\title{MOSAIC: An integrated framework for multiparametric, oedema- and damage-sensitive assessment using chemical shift-encoded MRI}

\author[1,2,*]{Katharina J Beck}
\author[1,3,*]{Imogen Thrussell}
\author[1,2]{Louis Dwyer-Hemmings} 
\author[1,2]{Jungwoo Kang} 
\author[1]{Rand Basha} 
\author[3]{Franscisco Torrealdea} 
\author[3]{Stephen Wastling} 
\author[2]{Jay Patel} 
\author[2]{Alison Gillingham} 
\author[4]{Frankie S Palmer}
\author[5]{Vanessa Morris}
\author[5]{Alexis Jones}
\author[5]{Madhura Castelino}
\author[2,6]{Saurabh Singh} 
\author[1,2]{Margaret A Hall-Craggs} 
\author[7,8]{Jon Packham, on behalf of the IDEAL investigators} 
\author[3,9]{Alan Bainbridge} 
\author[1,2,10]{Timothy JP Bray} 

\affil[ ]{\small
\textsuperscript{1}Centre for Medical Imaging, University College London;
\textsuperscript{2}Department of Imaging, University College London Hospital;
\textsuperscript{3}Department of Medical Physics, University College London Hospital;
\textsuperscript{4}Maidstone and Tunbridge Wells NHS Trust;
\textsuperscript{5}Department of Rheumatology, University College London Hospital;
\textsuperscript{6}Department of Targeted Intervention, University College London;
\textsuperscript{7}Department of Rheumatology, Midlands Partnership NHS Foundation Trust;
\textsuperscript{8}Academic Unit of Population and Lifespan Sciences, University of Nottingham;
\textsuperscript{9}Barking, Havering and Redbridge University Trust;
\textsuperscript{10}Hawkes Institute, University College London.
\textsuperscript{*}Katharina Beck and Imogen Thrussell contributed equally to this work.

\par\null\par
Corresponding author: Timothy J. P. Bray
(\texttt{t.bray@ucl.ac.uk})
}

\begin{document}
\maketitle

\begin{abstract}
Magnetic resonance imaging (MRI) plays a central role in the detection and characterisation of immune-mediated inflammation across inflammatory diseases. However, current approaches rely heavily on conventional MRI sequences such as short tau inversion recovery (STIR), which provide a composite signal influenced not only by the imaging `target' - active inflammation - but also by `non-target' chronic inflammatory lesions including fat metaplasia, sclerosis and erosion, as well as physiological marrow variation and biomechanical stress. Similarly, conventional $T_1$-weighted imaging is used to detect structural lesions such as fat metaplasia, but assessment is again confounded by multiple non-target processes. These issues limit our ability to detect and characterise both active inflammation and structural damage. Although there are several quantitative MRI (qMRI) approaches that enable more specific characterisation of each process, these are currently impractical for clinical use. There is a need for a clinically practical method that can better isolate and characterise the contributions of inflammation and structural damage, and thus improve disease assessment in clinical practice. 

To address this problem, we propose MOSAIC (Multiparametric Oedema- and damage-Sensitive Assessment using Chemical shift-encoded MRI), a framework that provides an interpretable way to disentangle and characterise multiple overlapping inflammatory processes. The framework incorporates (i) a simplified,  generalisable CSE-MRI acquisition suitable for routine clinical imaging, with an acquisition time of approximately 5 minutes, (ii) integrated generation and display of co-registered qualitative and quantitative images, including water-sensitive and fat-sensitive contrasts, and (iii) a simple, reproducible approach to deploying this method on any modern scanner. 

Using axial spondyloarthritis (axSpA), where the identification of bone oedema and fat metaplasia is crucial to diagnosis and monitoring, as an exemplar, we demonstrate that the proposed approach provides multiple advantages over conventional imaging assessment. These advantages include improved fat suppression / water isolation, improved detection of inflammation and damage and increased reader confidence, as well as enabling quantitative tissue phenotyping. Our results suggest that MOSAIC may detect inflammation that is not detected using conventional imaging. We demonstrate the feasibility of implementation both in an internal multi-scanner cohort and an external, multicentre study across multiple scanners, supporting future use in clinical care and trials. 
\end{abstract}

\section{Introduction}

Magnetic resonance imaging (MRI) has become an essential tool for the diagnosis and assessment of immune-mediated inflammatory diseases (IMIDs). For example, MRI plays a central role in standard care pathways for axial spondyloarthritis (axSpA), idiopathic inflammatory myositis (IIM), and Crohn’s disease, and its role is expanding in other common inflammatory conditions such as rheumatoid arthritis (RA), psoriatic arthritis (PsA) and juvenile idiopathic arthritis (JIA). In axSpA in particular, the identification of inflammation and structural damage on MRI is often crucial to diagnosis \cite{bray_recommendations_2019}. Furthermore, across IMIDs, the role of MRI is becoming even more important as a variety of new immunomodulatory treatments (which are effective but have important side-effects, and are expensive) have emerged, and as imaging is gradually evolving towards a structured, longitudinal approach. This structured approach has recently been conceptualised as inflammation staging \cite{Wagner2026InflammationDisease}. With this staging approach, it is crucial that MRI can not only able to detect inflammation but can also quantify it accurately and precisely monitor changes over time, in order to optimise therapy throughout the disease course. It is also important that MRI can accurately distinguish between inflammation and structural damage because prevention of damage is a key goal of therapy \cite{Wagner2026InflammationDisease} and structural lesions play an important role in diagnostic assessment \cite{bray_recommendations_2019}. 

In conventional clinical imaging, MRI-based assessment of bone and soft tissue inflammation relies on sequences such as the $T_2$-weighted short inversion time inversion recovery (STIR) sequence \cite{BydderSTIR}. On STIR images, regions of increased signal are interpreted as indicating active inflammation, with imaging–histopathology correlation studies suggesting that these regions correspond to inflammatory exudate \cite{appel_correlation_2006, mcqueen_high-grade_2007}. This exudate is thought to give rise to STIR hyperintensity through multiple mechanisms, including (i) increased tissue water content with a concomitant reduction in fat content, and (ii) increased $T_2$ of the water compartment ($T_{2\mathrm{water}}$) \cite{Bray2018, Gollifer2023AMRI}. Despite its sensitivity to these processes, conventional imaging such as that performed using STIR sequences has several important limitations. The central problem is that conventional imaging provides a composite signal reflecting multiple underlying tissue properties and cannot disentangle changes in water content, fat content, and $T_{2,\mathrm{water}}$. This means that assessments of inflammation can be confounded by other tissue processes such as those associated with chronic inflammation, including fat metaplasia, sclerosis, and erosion, as well as physiological marrow variation and biomechanical stress \cite{Bray2018,Bray2019a,Gollifer, Agten2018PostpartumMRI,Varkas2025Long-termStudy,Varkas2018EffectStudy,Bressem2026PrevalenceStudy}. This issue is worsened by fat suppression that is often imperfect, with quality varying between individuals \cite{Krinsky1996NonspecificityInterpretation,Shuman1991ImprovedDisplay}, leading to residual fat signal that can obscure or mimic inflammatory change and thus cause under- or over-estimation of the inflammation burden. With STIR imaging, it is also exacerbated by the use of an inversion pulse, which attenuates the water signal as well as the fat signal, thus reducing signal-to-noise ratio (SNR) and hampering the detection of inflammation. The use of active fat suppression also indirectly increases the length of the acquisition, because compositional information is discarded and must be recovered through the use of using additional sequences (typically $T_1$-weighted imaging is performed in addition to STIR), necessitating compromises elsewhere in the acquisition.

A similar problem applies to the detection of structural lesions: for example, when assessing fat metaplasia, $T_1$-weighted imaging is sensitive not only to changes in fat content but also to multiple non-target processes including sclerosis, fibrosis, inflammation and physiological marrow variation, again leading to inaccuracy and imprecision in imaging assessments. Similar issues apply to imaging of muscle, bowel and other inflamed tissues. Together, these limitations reduce both the accuracy and precision of conventional MRI sequences for detecting and characterising inflammation across a variety of tissues and clinical settings. 

A potential way to improve upon conventional sequences is the use of chemical shift-encoded (CSE-MRI) turbo spin-echo sequences, often referred to as TSE Dixon (TSED), which provide more uniform and reliable fat suppression and improved signal-to-noise efficiency \cite{Ozgen2017,Huang2020QualitativeProtocol,Athira2022DiagnosticSacroiliitis,Deppe2026High-ResolutionSpondyloarthritis}. These methods generate water-only images that are highly sensitive to oedema and can also provide fat-specific images \cite{Omoumi2022TheImaging} with minimal increase in scan time. However, their interpretation remains primarily qualitative, and they do not fully characterise the underlying tissue properties or address the confounding effects of fat, sclerosis and other lesions on the assessment of  inflammation. 

Quantitative MRI (qMRI) approaches can potentially address these limitations by separating water and fat signal contributions and then separately estimating the properties of the water and fat compartments. For example, a method known as IDEAL-CPMG \cite{IDEALCPMG,IDEALCPMG_NMRBiomed} enables estimation of $T_{2\mathrm{water}}$ and $T_{2\mathrm{fat}}$, but is not widely available and is challenging to implement in multisite studies. Similarly, extended phase graph (EPG)-based $T_2$ modelling with water–fat separation can be employed \cite{Marty2016SimultaneousCompensation,Keene2020T2Algorithms,Santini2021FastMRI,Barbieri2024AAcquisitions}, but these approaches are sensitive to the underlying assumptions \cite{Keene2020T2Algorithms}, may fail at higher fat fraction or require constraints from other imaging \cite{Santini2021FastMRI} and  do not fully exploit the available signal information (particularly phase). These issues, together with practical constraints such as inter-vendor sequence variations, make them challenging to implement in routine care and multicentre clinical trials.

Recently, Gollifer et al. \cite{Gollifer} described a method using multiple TSED blocks with effective echo time increments, enabling separation of water and fat signal contributions and estimation of water-specific $T_2$. These blocks are easy to implement without research licenses or specialist expertise, and thus this approach provides an accessible and practical way to disentangle inflammation and damage and to move beyond the composite signal of STIR imaging. However, the method was implemented using an idealised acquisition, where the use of $180^\circ$ refocusing pulses and multiple effective echo times resulted  in high specific absorption rate (SAR) levels, limiting access for some groups and leading to acquisition times that are prohibitively long for standard clinical practice.

Overall, there remains a need for an approach that is (i) clinically practical in terms of acquisition time and coverage, (ii) capable of separating and quantifying underlying tissue properties, and (iii) suitable for reproducible implementation across scanners and imaging environments.

In this work, we propose MOSAIC (Multiparametric Oedema- and damage-Sensitive Assessment using Chemical shift-encoded MRI), a framework for acquisition, interpretation and analysis, designed to address these requirements. MOSAIC defines a structured approach to acquisition, image generation, and deployment. It includes (i) a simplified and accelerated acquisition scheme based on the method of Gollifer et al. \cite{Gollifer}, incorporating modifications to enable routine clinical use, (ii) generation and display of co-registered qualitative and quantitative image contrasts, including water-only imaging, fat-sensitive imaging, fat fraction, and water-specific $T_2$, and (iii) a generalisable implementation strategy based on a priori parameter ranges that supports simple and reproducible deployment on any modern scanner. We evaluate this framework using phantom experiments to show its ability to disentangle simultaneous changes in the properties of interest, followed by in vivo studies in people with known or suspected  axial spondyloarthritis (axSpA) to assess real-world performance and the feasibility of multi-scanner deployment.

\section{Framework description}

\subsection{Purpose}
\begin{figure*}[h]
    \centerline{\includegraphics[width=1.1\linewidth]{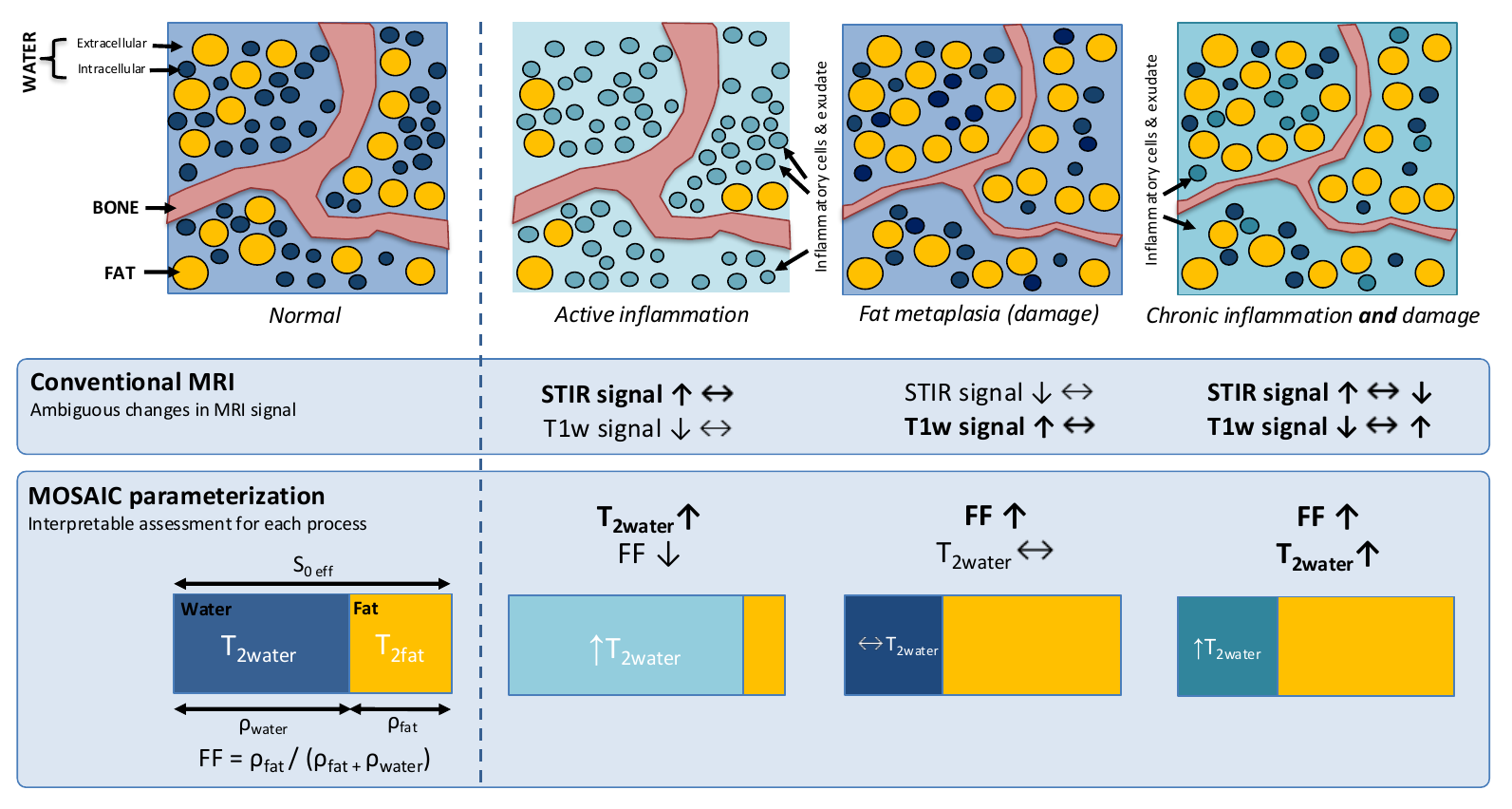}}
    \caption{\textbf{Schematic illustration explaining the concepts underpinning MOSAIC.} Depictions of different inflammatory states are shown in the top row; the typical conventional MRI signal associated with these states is shown in the second row, and changes in the tissue properties that can be captured by the MOSAIC framework are shown in the bottom row. Whereas the conventional MRI tissue properties represent the underlying pathology in an ambiguous way, the MOSAIC parameterisation aims to provide more specific, interpretable assessments of the underlying processes, which have much less overlap between pathological states. In general, $T_{2water}$ is regarded as an inflammatory biomarker and FF is regarded as a marker of fat metaplasia. $S_{0 eff}$ is a marker of bone density, which varies due to sclerosis and erosion (not included on the pathological states for simplicity). Note that MOSAIC also incorporates `conventional' images that are akin to those used in conventional MRI but better reflect the parameterisation shown here than standard conventional MRI, and may increase the familiarity of interpretation. Further detail on this point is provided in Figure \ref{schematic2}. \label{schematic1}}
    \end{figure*}

Inflammation and structural damage in bone and soft tissue are characterised by alterations in multiple underlying tissue properties, including water content, fat composition, and relaxation properties. In conventional MRI, these effects are combined within a single composite signal, meaning that information about the underlying tissue is lost and that multiple combinations of tissue properties can be indistinguishable. This limits our ability to distinguish active inflammation from other processes, including those due to chronic inflammation (fat metaplasia, sclerosis and erosion) and physiological marrow variation, as shown in the second row of Figure \ref{schematic1}. 

The proposed approach is motivated by the need to disentangle these contributions and enable more specific characterisation (`isolation') of individual pathological processes. By separating water and fat signal components and then providing water- and fat-specific assessments, it aims to represent distinct pathophysiological processes within distinct images and/or parameter maps, such that particular pathological states have unique combinations of features, as shown in the third row of Figure \ref{schematic1}. 

To do this in a translatable and generalisable way, it incorporates three important elements: (i) simplified, clinically-optimised acquisition, (ii) integrated conventional and quantitative image generation and display, and (iii) a system for generalisable implementation across scanners.

\subsection{Simplified, clinically-optimised acquisition}

We use a simplified version of the chemical shift-encoded turbo spin-echo acquisition described by Gollifer et al. \cite{Gollifer}. Briefly, the Gollifer method acquires multiple TSE Dixon acquisitions with incremental effective echo times. Separated fat and water images are reconstructed for each effective echo time. The bandwidth, echo train length and echo ordering are fixed to be the same at each effective TE ($TE_{eff}$).  $T_{2 water}$ is estimated by fitted a mono-exponential function to the water signal amplitude at each $TE_{eff}$.  Fat Fraction (FF) is estimated by first separately estimating the water and fat signals at $TE_{eff}$ = 0ms, and then using FF = fat / (water + fat).  

We incorporate two simplifications to the Gollifer approach to enable clinically feasible scan times: reduced refocusing flip angle (RFA), and reduced number of echo times (nTE). Reducing the RFA provides a route to lowering SAR and enabling greater spatial coverage. Combinining this with nTE reduction allows acquisition times to be brought within clinically acceptable limits. In addition to maintaining quantitative accuracy, the chosen effective echo times allow straightforward, interpretable conventional assessment, as detailed in the following section.

\begin{figure*}[h]
    \centerline{\includegraphics[width=1.1\linewidth]{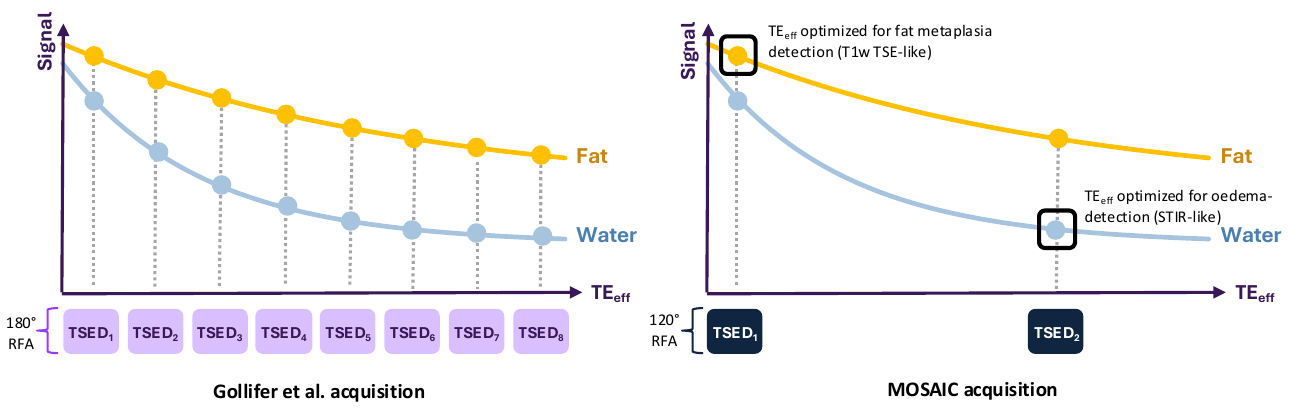}}
    \caption{\textbf{Schematic describing the proposed simplifications to the Gollifer method.} As previously, a series of TSE Dixon (TSED) blocks are used to generate both water and fat images for each effective echo time ($TE_{eff}$). However, for the MOSAIC method only two TSED blocks are used, with a lower refocusing flip angle (RFA). Importantly, the two blocks are chosen so that the separated water and fat images provide useful and familiar conventional image contrast, whilst also enabling $T_{2water}$, $T_{2fat}$ and fat fraction estimation. Note that the decay curves showed here are based on healthy bone marrow, where $T_{2water}$ is typically shorter than $T_{2fat}$ \cite{Schick1992ProtonSpectroscopy,Mulkern1994BoneStudies}, although this relationship can be reversed in areas of inflammation.
    \label{acqSchematic}}
    \end{figure*}

\begin{figure*}[h]
    \centerline{\includegraphics[width=500pt]{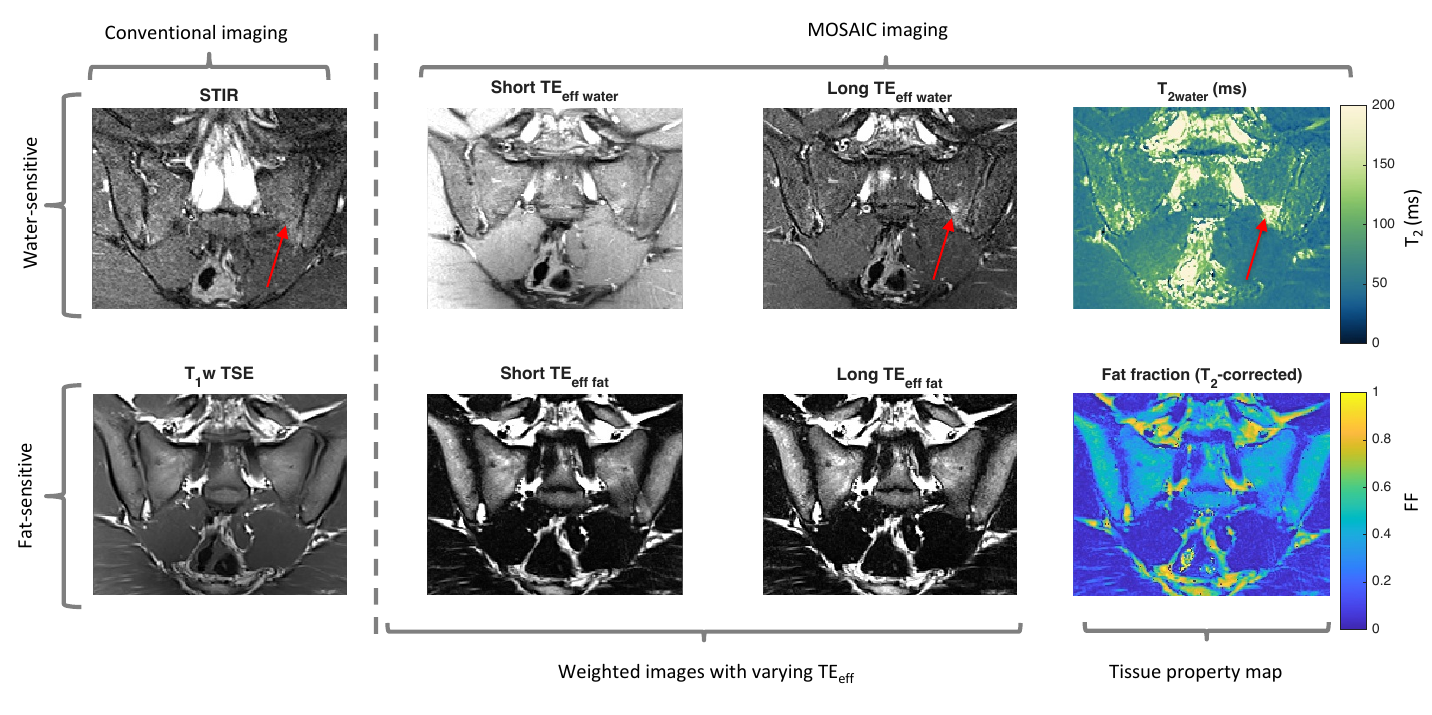}}
    \caption{\textbf{Example of qualitative and quantitative images generated in the MOSAIC framework, compared to conventional imaging}. Conventional images are shown in the left column, and MOSAIC images are shown in the second to fourth columns. Specifically, weighted images with varying $TE_{eff}$ are shown in the second and third columns, and quantitative tissue property maps are shown in the fourth column. Water-sensitive images are shown in the top row, and fat sensitive images are shown in the bottom row. An area of inflammation shown on the long $TE_{eff}$ water images and $T_{2water}$ maps (top row, third and fourth columns), but not on the STIR images (top left), is highlighted with a red arrow.  \label{schematic2}}
    \end{figure*}

\subsection{Integrated quantitative and conventional inflammation assessment}

From the above acquisition, we generate co-registered conventional and quantitative image contrasts relevant to inflammatory imaging, including (i) water-only images for oedema-sensitive assessment, (ii) fat-only images for fat-sensitive assessment, (iii) $T_{2water}$ for quantitative oedema detection and characterisation and (iv) fat fraction for quantitative assessment of marrow composition. `In phase' or proton density images can also be generated to enable assessment of altered bone mineral density, for example in the context of sclerosis. The set of images shown in Figure \ref{schematic2} enables evaluation of inflammatory and structural lesion types, using both conventional and quantitative approaches, within a unified imaging framework. This means that the images are clinically recognisable and reduces a potential barrier to the use of quantitative images. 

This scheme enables both qualitative and quantitative assessment of both oedema and fat deposition. From a qualitative perspective, the long $TE_{eff}$ water images are theoretically preferable to the short $TE_{eff}$ images for detection due to their greater $T_{2water}$ weighting, whilst the short $TE_{eff}$ fat images are preferred for the detection of fat metaplasia due to their superior signal-to-noise ratio. These considerations enable reduction of the number of images needing assessment (four rather than six) and could increase the efficiency of radiological assessment.

\subsection{A system for generalisable implementation across scanners}

The acquisition is designed for simple, clinically-accessible implementation across scanners and vendors. The TSE Dixon `blocks' required to implement the framework are readily available on all modern scanners, and we specify \textit{a priori} parameter ranges that guide sequence configuration, allowing individual scanners to be set up to maintain consistent image characteristics. This approach supports translation into routine clinical practice. Example manuals and sequence parameter information forms are provided in the Appendix. 

\section{Evaluation methods}

\subsection{Overview}
The evaluation strategy was designed to encompass the elements of the MOSAIC framework. We first assessed the effect of acquisition simplifications, ensuring that the method retained its previously-demonstrated ability \cite{Gollifer} to disentangle simultaneous changes in $T_{2\mathrm{water}}$ and fat fraction with the proposed acquisition simplifications. Having demonstrated that this ability is retained, we then assessed the performance of the simplified method for detecting and quantifying inflammation and fat metaplasia compared to conventional imaging \textit{in vivo}, focusing first on an internal cohort, where we had full access to the scanners and control of the protocol. Finally, to show the generalisability of our approach, we performed a feasibility and performance assessment across scanners and vendors in an external multicentre study, where implementation was achieved by providing manuals and sequence parameter information forms to local teams. 

\subsection{Evaluation of acquisition modifications}
\label{subsubsection:Acquisition modifications}

The effect of the acquisition modifications was evaluated in phantoms as this enabled us to scan long enough to include  multiple different acquisitions, avoid motion artefact, and evaluate our methods against known tissue properties, with assessment of confounding effects. This evaluation focused on ensuring that the properties of the full protocol, as described by Gollifer et al. \cite{Gollifer}, were retained, rather than focusing on perfect quantitative accuracy. This reflects the primary goal of disentangling overlapping processes, as described in the framework overview and previously by Gollifer et al \cite{Gollifer}. 

\subsubsection{Phantom construction}
A FF-$T_{2water}$-varying phantom was constructed in house, using the approach taken by Gollifer et al. \cite{Gollifer}, which was in turn based on an earlier phantom by Hines et al. \cite{Hines2009}. In the Gollifer approach, variations in $T_{2water}$ are created by varying the agar concentration; in both the Gollifer and Hines phantoms, peanut oil is used as a fat fraction modifier, and is assumed to be an accurate mimic of human fat due to its similar chemical composition \cite{OzcanMSeven2003b}. Our phantom consisted of twelve containers, each an emulsion with a different combination of agar concentration (2\%, 3\%, and 4\% to vary $T_{2water}$) and FF (0\%, 20\%, 40\%, and 60\% by volume). For each container, the necessary volume of peanut oil was measured out by weight, assuming the density of peanut oil (0.916 g/cm\textsuperscript{3}). Sodium dodecyl sulphate (surfactant; Sigma-Aldrich) was added to the peanut oil and gently mixed to form an initial emulsion, ensuring a final sodium dodecyl sulphate concentration in the mixture of approximately 30 mM. The 2\%, 3\%, and 4\% wt/vol agar solutions were heated before being added to each container. The materials in each container were mixed and left to cool at room temperature to form the solid or semi-solid phantoms. Where phantoms were semi-solid, they were agitated by hand prior to scanning. The temporal stability of the phantom was sufficient to allow for the experiments described here.




\subsubsection{Experiments}

Phantom images were first acquired using the full Gollifer et al. \cite{Gollifer} protocol, comprising TSE Dixon blocks with eight evenly-spaced echo times between 28ms and 129ms, and using a 180\textdegree \ refocusing flip angle. This acquisition was then modified by reducing the refocusing fip angle to 150\textdegree \  and 120\textdegree. Measurements obtained with reduced refocusing flip angles (150\textdegree \ and 120\textdegree) were compared against those obtained with the 180\textdegree \ flip angle. For each RFA, shortened dual-$TE_{eff}$ protocols were generated by subsampling from the full eight acquisitions. Phantom experiments were performed on a single scanner (Siemens Vida 3T).

Measured $T_{2water}$ and FF values from pairs of techniques were compared using linear regression, with 95\% confidence intervals (CIs) calculated for the slope and intercept, and Bland-Altman analyses, with calculation of the coefficient of variation, mean difference, the 95\% limits of agreement (LOAs).  




\subsection{Evaluation of performance \textit{in vivo} - internal cohort}
\textit{In vivo} imaging was performed in an internal, multicentre cohort of patients with diagnosed or suspected axSpA at our institution.  

\subsubsection{Setup and implementation}

After an initial setup and optimisation phase using representative scanners, a set of recommended sequence parameters were developed for use across all 1.5T and 3T scanners. The recommendations were based on a 1.5T Siemens Avanto Fit and a 3T Siemens Vida, which were amongst the most common scanners in the external cohort. Briefly, the recommendations were, for 1.5T, $[TE_{eff1} \ TE_{eff2}] = [27 \  68]$ ms, and for 3T, $[22 \ 79]$ ms; the TR recommendations were 3010 ms at 1.5T and 5000ms at 3T. Note that the first (lower) $TE_{eff1}$ was set to above 20ms to reduce blurring. Fat-water separation was performed in-line using the scanners' own reconstruction; for each $TE_{eff}$, we reconstructed and exported water-only, fat-only, in-phase and opposed-phase images. The receive bandwidth was matched between $TE_{eff}s$; recommended values were 260Hz/px (1.5T) and 444Hz/px (3T). 

For the internal cohort, implementation was performed across two 3T Siemens systems (Vida), one 1.5T Siemens system (Avanto) and one 3T Philips system (Achieva). Conventional STIR and $T_1$w TSE sequences were also acquired. Slice prescription and field of view were matched across sequences to allow direct comparison between scanners and vendors.

\subsubsection{Recruitment}

Patients with known or suspected axSpA requiring MRI scans for diagnosis or disease assessment were recruited from specialist rheumatology clinics. Patients were excluded if they had a contraindication to MRI scanning, as determined by standard clinical criteria. 

\subsubsection{Assessment of water isolation / fat suppression quality}

In order to ascertain the ability of MOSAIC to isolate the water signal (`suppress fat') without potential confounds from pathology, we first assessed fat suppression quality in normal tissue across the field-of-view. 

\paragraph{Qualitative assessment of water isolation / fat suppression quality}

For qualitative assessment of fat suppression, two musculoskeletal radiologists assigned a dedicated fat suppression quality score for STIR and MOSAIC, as detailed in Table \ref{table:fatSuppressionQualityScore}. For MOSAIC, fat suppression quality was assessed on the long-$\mathrm{TE}_{\mathrm{eff}}$ water-only image, as this was the closest equivalent of the STIR image. Each patient's score is the mean of two independent readers. 

\begin{table}[h]
\centering
\begin{tabular}{l|l}
Score & Description \\\hline
4 & Good quality fat suppression throughout the field of view  \\
3 & \makecell[l]{Minor failure of fat suppression (either homogenous or focal  unsuppressed fat), not affecting \\ diagnostic confidence}  \\
2 & \makecell[l]{Significant failure of fat suppression (either homogenous or focal  unsuppressed fat),  affecting \\ diagnostic confidence}  \\
1 & Poor fat suppression, non-diagnostic
\end{tabular}
\caption{Fat suppression quality score.}
\label{table:fatSuppressionQualityScore}
\end{table}

\paragraph{Quantitative assessment of water isolation / fat suppression quality}

For quantitative assessment of fat suppression, we aimed for an evaluation representative of the oedema detection task that MOSAIC is designed for: we used the psoas muscle as a proxy for bone marrow oedema and subcutaneous fat as a proxy for non-inflamed bone marrow. Specifically, contrast-to-noise ratio between muscle and fat was calculated using

 \begin{equation}
\mathrm{CNR_{muscle}}
= \frac{S_{\mathrm{muscle}} - S_{\mathrm{fat}} }{\sigma_{\mathrm{fat}}}
\end{equation}

where $\mathrm{CNR}$ is contrast to noise ratio, $S_{\mathrm{muscle}}$ and $S_{\mathrm{fat}}$ denote the mean signal within muscle and fat regions of interest (ROIs), respectively, and $\sigma_{\mathrm{fat}}$ is the standard deviation of signal within the fat ROI.  Increased $\mathrm{CNR_{muscle}}$ indicates better fat suppression. This assessment was performed by two musculoskeletal radiologists, who each independently evaluated the two anonymised image sets for twenty-eight study subjects. 

\subsubsection{Assessment of inflammation isolation / detection}

\paragraph{Qualitative assessment of bone marrow oedema conspicuity}

Two musculoskeletal radiologists independently evaluated two anonymised image sets, which were presented separately and in random order: (a) oblique coronal STIR images and (b) MOSAIC images, again consisting of $T_{2water}$ maps displayed alongside long TE\textsubscript{eff}. For each participant and each image type, each radiologist assigned a bone marrow oedema conspicuity score, developed based on similar image quality frameworks in pelvic and prostate MRI \cite{fujimoto_blade_2011, becker_taking_2023, giganti_understanding_2021}, as detailed in Table~\ref{tab:bmoScore}. 


\begin{table}[h]
\centering
\begin{tabular}{l|l}
Score & Description \\\hline
4 & Areas of BMO are clearly visible \\
3 & \makecell[l]{Minor loss of BMO clarity, not affecting confidence in oedema \\ detection and/or burden assessment} \\
2 & \makecell[l]{Significant loss of BMO clarity, affecting confidence in oedema \\ detection and/or burden assessment} \\
1 & \makecell[l]{Severe loss of BMO clarity, meaning that the scans are not useful \\ for oedema detection and/or burden assessment}
\end{tabular}
\caption{Bone marrow oedema conspicuity score.}
\label{tab:bmoScore}
\end{table}

\paragraph{Quantitative assessment of bone marrow oedema conspicuity}

To quantitatively assess BMO conspicuity, two readers manually segmented regions of subchondral sacroiliac bone marrow oedema in the same set of anonymised patient images, using ITK-SNAP \cite{yushkevich_user-guided_2006}. For MOSAIC, TSE Dixon long TE\textsubscript{eff} water-only image was presented alongside the $T_{2water}$ map, reflecting the intended clinical use for oedema detection. For selected oedema ROIs, a corresponding control ROI was placed in visually normal S1 or S2 interforaminal bone marrow within the same image slice. Contrast-to-noise ratio (CNR) was calculated for matched bone marrow oedema ROIs in both STIR, long TE\textsubscript{eff} water-only and $T_{2water}$ images as:

\begin{equation}
\mathrm{CNR}_{\mathrm{oedema}} =
\frac{S_{\mathrm{oedema}} - S_{\mathrm{bone}}}{\sigma_{\mathrm{bone}}}
\end{equation}

where $S_{\mathrm{oedema}}$ and $S_{\mathrm{bone}}$ denote the mean signal within oedema and control ROIs, respectively, and $\sigma_{\mathrm{bone}}$ is the standard deviation of signal within the control ROI. When a patient had multiple areas of bone marrow oedema, up to three representative lesions were chosen, and a volume-weighted average CNR was taken.  Additionally, to determine whether any additional inflammation was detected by MOSAIC, the total oedema volume was recorded and compared between MOSAIC and STIR.


\subsubsection{Assessment of fat metaplasia isolation / detection}

\paragraph{Qualitative assessment of fat metaplasia conspicuity}

The method was repeated for assessing fat metaplasia conspicuity. One musculoskeletal radiologist assessed the anonymised image sets, this time reviewing fat sensitive MOSAIC sequences (FF maps alongside the short TE\textsubscript{eff} fat only image) and a conventional $T_1$ weighted sequence. Fat metaplasia conspicuity score is detailed in Table~\ref{tab:fmScore}. 

\begin{table}[h]
\centering
\begin{tabular}{l|l}
Score & Description \\\hline
4 & Areas of FM are clearly visible \\
3 & \makecell[l]{Minor loss of FM clarity, not affecting confidence in FM \\ detection and/or burden assessment} \\
2 & \makecell[l]{Significant loss of FM clarity, affecting confidence in FM \\ detection and/or burden assessment} \\
1 & \makecell[l]{Severe loss of FM clarity, meaning that the scans are not useful \\ for FM detection and/or burden assessment}
\end{tabular}
\caption{Fat metaplasia (FM) conspicuity score.}
\label{tab:fmScore}
\end{table}

\paragraph{Quantitative assessment of fat metaplasia conspicuity}

Two readers manually segmented subchondral fat metaplasia using ITK-SNAP on the MOSAIC vs conventional sequences. Again, a control ROI was placed in visually-normal interforaminal bone.

\begin{equation}
\mathrm{CNR}_{\mathrm{FM}} =
\frac{S_{\mathrm{FM}} - S_{\mathrm{bone}}}{\sigma_{\mathrm{bone}}}
\end{equation}

where $S_{\mathrm{FM}}$ and $S_{\mathrm{bone}}$ denote the mean signal within fat metaplasia and control ROIs, respectively, and $\sigma_{\mathrm{bone}}$ is the standard deviation of signal within the control ROI. Paired comparisons between $T_1$w, short TE\textsubscript{eff} fat only sequences and FF CNR were performed. Segmented fat metaplasia volumes were compared.

\subsection{Feasibility of multicentre implementation - external  cohort}

The feasibility of implementing MOSAIC across multiple imaging sites was evaluated in an external multicentre cohort comprising eight sites. All sites were provided with a setup manual, and remote meetings with the central research team were held to facilitate implementation. Following setup, scanner qualification was performed through central review of phantom images acquired at each site and uploaded to dedicated site-specific folders on a centralised imaging informatics platform (XNAT). During qualification, phantom images and associated DICOM metadata were reviewed against predefined sequence parameter specification forms to ensure protocol compliance. Any deviations were communicated to the respective sites, and approval was granted only once compliance had been achieved. Following qualification, patient images and DICOM metadata were reviewed on an ongoing basis by the central research team to identify image artefacts, deviations from the prescribed acquisition parameters and missing image series, with corrective action taken where necessary.

\section{Results}

\subsection{Effect of acquisition modifications}
\subsubsection{Effect of reduced refocusing flip angle}
The $T_{2water}$ estimates from TSE Dixon showed minimal loss of fidelity with a reduction in flip angle (Figure 4). For the Bland-Altman LOA analysis, comparing the $180^\circ$ vs $120^\circ$ flip angles, the mean difference in $T_{2water}$ was 5.66 ms and the 95\% LOAs were \textminus5.94 to 17.26 ms (Figure 4). For FF, the mean difference was \textminus1.03 \% and the 95\% LOAs were \textminus2.96 to 0.9 \%. 



\subsubsection{Reduced measurement number}
The $T_{2water}$ estimates from TSE Dixon showed minimal loss of fidelity with an abbreviated protocol using only two effective echo times (Figure 4). For the Bland-Altman LOA analysis, the mean difference was  0.06 ms and the 95\% LOAs were \textminus9.34 to 9.45 ms. FF estimates also showed minimal difference with the two echo protocol (mean difference was  \textminus0.51 \% and the 95\% LOAs were \textminus3 to 1.98 \%).


\begin{figure}
    \centering
    \makebox[\linewidth][c]{%
  \includegraphics[width=1.1\linewidth]{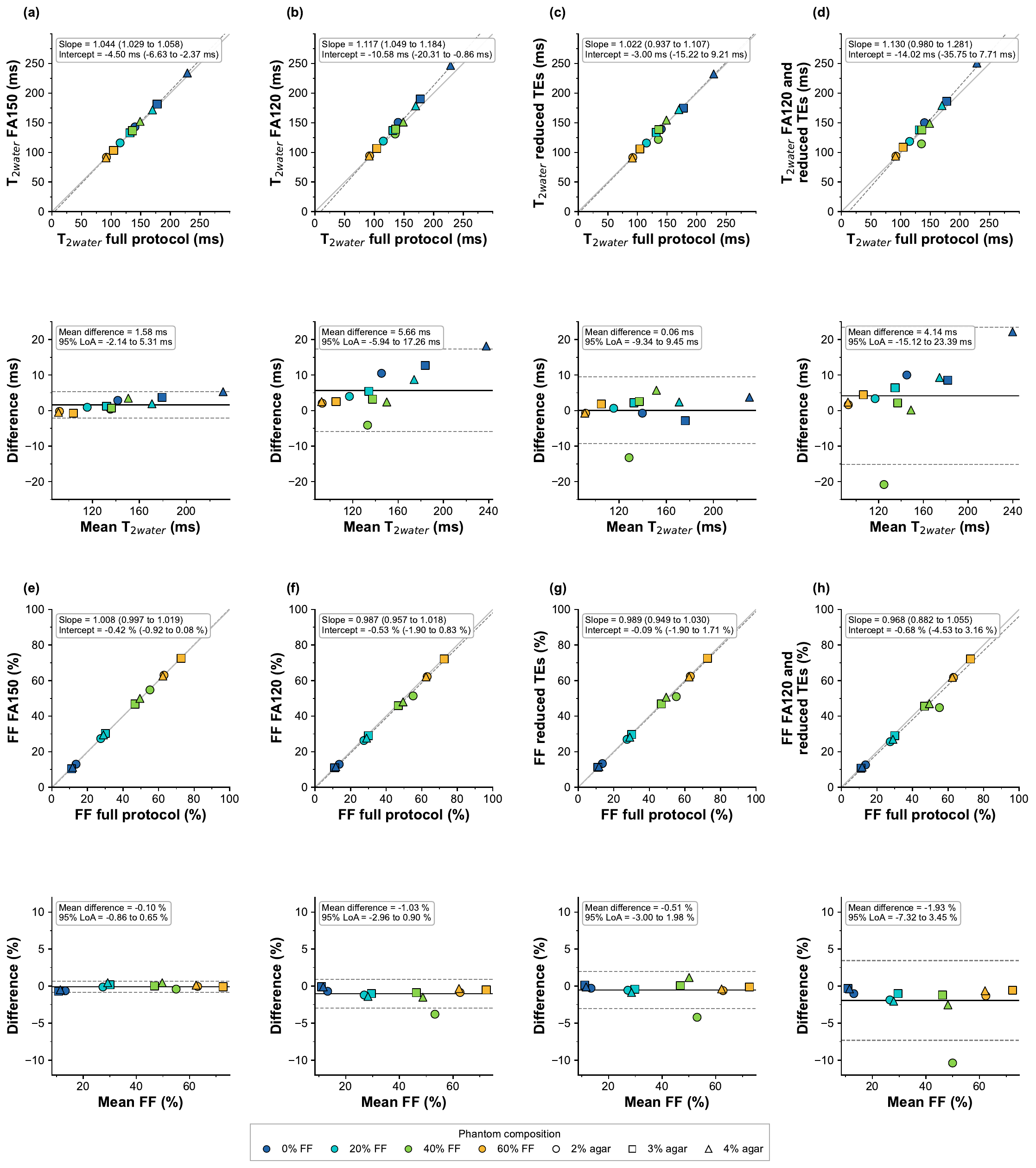}%
  }
    \caption{\textbf{Impact of acquisition simplifications on measurement accuracy.} Agreement of $T_{2\mathrm{water}}$ (a-d) and FF (e-h) measurements between the reference protocol (flip angle [FA] 180$^\circ$, all seven effective echo times [TEs]: 28, 37, 46, 55, 83, 101, and 129 ms) and four simplified acquisitions in a fat-water phantom. The simplified acquisitions are (a, e) FA 150$^\circ$, all TEs; (b, f) FA 120$^\circ$, all TEs; (c, g) FA 180$^\circ$, reduced TEs (28 and 129 ms); and (d, h) FA 120$^\circ$, reduced TEs (28 and 129 ms). Top row: $T_{2\mathrm{water}}$ or FF of each protocol plotted against the reference $T_{2\mathrm{water}}$ or FF. Each point represents the mean $T_{2\mathrm{water}}$ or FF within one phantom vial ROI. Marker colour indicates fat fraction (FF) and marker shape indicates agar concentration. Solid grey line is y=x, dashed grey line is the linear regression fit. Bottom row: corresponding Bland-Altman plots showing the difference in $T_{2\mathrm{water}}$ or FF (abbreviated protocol $-$ reference) against the mean of the two measurements. Solid black line indicates the mean difference, the dashed grey lines indicate the 95\% limits of agreement.}
    \label{fig:phantomResults}
\end{figure}


\subsection{In vivo performance assessment - internal cohort}

\subsubsection{Demographics}

Thirty-three participants were included in the study and underwent MRI. Five were excluded because the protocol was incomplete (one or more sequences not available for analysis). The remainder of the 28 participants (15 male, 13 female, median age 36, age IQR 31 to 45) had a diagnosis of axSpA (18, 64\%) or undifferentiated back pain (10, 36\%).

\begin{table}[h]
\centering
\begin{threeparttable}
\label{tab:characteristics}
\begin{tabular}{@{}l r@{}}
\toprule
\midrule
\multicolumn{2}{@{}l}{\textit{Demographics}} \\
\quad Age, years & 36 (31--45) \\
\quad Male sex & 15 (53.6) \\
\addlinespace
\multicolumn{2}{@{}l}{\textit{Diagnosis}} \\
\quad Established axSpA & 18 (64.3) \\
\quad Undifferentiated back pain & 10 (35.7) \\
\addlinespace
\multicolumn{2}{@{}l}{\textit{Serology}} \\
\quad HLA-B27 positive & 9/16 (56.3) \\
\bottomrule
\end{tabular}
\caption{Clinical and demographic characteristics of the study cohort (\textit{n}~=~28)}
\begin{tablenotes}\footnotesize
\item \textit{Note}: Data are presented as \textit{n} (\%) or median (IQR). HLA-B27 status is provided for participants with established axSpA only. HLA-B27 status was unknown in 2 of 18 participants. Abbreviations: axSpA, axial spondyloarthritis; HLA, human leukocyte
antigen; IQR, interquartile range.
\end{tablenotes}
\end{threeparttable}
\end{table}

\subsubsection{Example images}

Examples of STIR and MOSAIC images are provided in Figures \ref{fig:bmoInVivo} and \ref{fig:fatInVivo}. In regions of bone marrow oedema, increased signal on long-$TE_{eff}$ water-only images was associated with elevated $T_{2,\mathrm{water}}$ and reduced fat fraction / increased water fraction (Figure \ref{fig:bmoInVivo}). Areas of fat metaplasia demonstrated increased signal on short-$TE_{eff}$
fat-only images and increased fat fraction (Figure \ref{fig:fatInVivo}). 

\subsubsection{Fat suppression quality}

\begin{figure}
    \centering
    \makebox[\linewidth]{%
  \includegraphics[width=0.7\linewidth]{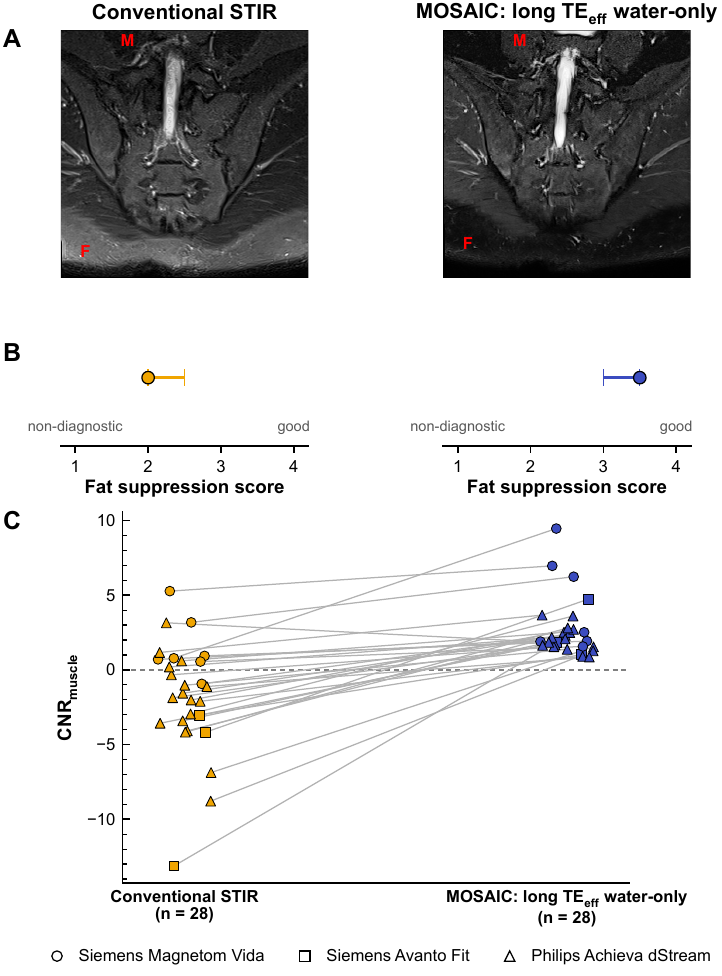}%
  }
    \caption{\textbf{Fat suppression in fluid sensitive sequences: long
    $\mathrm{TE}_{\mathrm{eff}}$ water only vs STIR.}
    (A)~Example oblique coronal slice of the sacroiliac joint from the same
    patient, acquired with conventional STIR and MOSAIC long
    $\mathrm{TE}_{\mathrm{eff}}$ water-only. Inhomogeneous fat suppression is
    visible in the subcutaneous fat (labelled F) on STIR. Psoas major muscle is labelled M.
    (B)~Qualitative fat-suppression scores for STIR and MOSAIC, graded
    on a 4-point scale (1, poor, non-diagnostic; 2, significant failure affecting diagnostic confidence; 3, minor failure not affecting diagnostic confidence;
    4, good throughout the field of view). Markers show the median and whiskers the interquartile
    range. 
    (C)~Paired muscle-to-fat contrast-to-noise ratio. Grey lines join measurements from the same patient. The dashed line marks
    $\mathrm{CNR} = 0$, below which fat appears paradoxically higher signal than muscle, indicating
    failed fat suppression.}
    \label{fig:fatSuppression}
\end{figure}

In 28 participants who underwent both conventional STIR and MOSAIC imaging, MOSAIC provided better suppression of subcutaneous fat signal (Figure~\ref{fig:fatSuppression}). For the qualitative assessment, the median [IQR] fat-suppression quality score, averaged across the two readers, was 3.5 [3.0--3.5] for MOSAIC and 2.0 [2.0--2.5] for STIR (Figure~\ref{fig:fatSuppression}). MOSAIC scored higher in 26 of 28 participants and equal in 2. For the quantitative assessment, 
$\mathrm{CNR}_{\mathrm{muscle}}$ was higher with MOSAIC in 27 of 28 patients (median [IQR], $2.00$ [$1.56$--$2.74$] for MOSAIC vs $-1.34$ [$-3.45$--$0.63$] for STIR). The subcutaneous fat signal was paradoxically higher than the muscle signal ($\mathrm{CNR}_{\mathrm{muscle}} < 0$) in 18 of 28 (64\%) STIR acquisitions, but in no MOSAIC long-$\mathrm{TE}_{\mathrm{eff}}$ water-only images. The negative $\mathrm{CNR}_{\mathrm{muscle}}$
on STIR occurred on all three scanners (Philips Achieva dStream, 14/18; Siemens Avanto Fit, 3/3; Siemens Magnetom Vida, 1/7). 

\subsubsection{Inflammation detection}

\begin{figure}
    \centering
    \makebox[\linewidth][c]{%
  \includegraphics[width=1.1\linewidth]{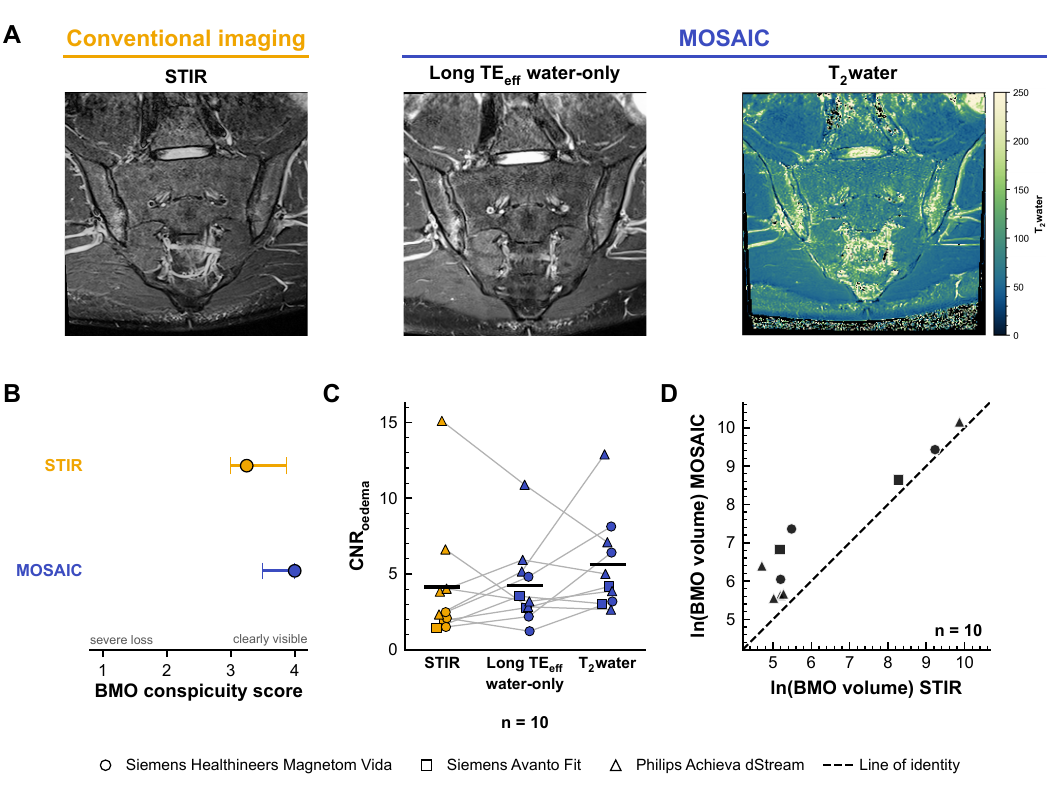}%
  }
    \caption{\textbf{Detection of inflammation: MOSAIC vs conventional imaging.}
    Comparison of bone marrow oedema (BMO) depiction with conventional STIR and
    MOSAIC imaging in 10 participants with sacroiliac joint BMO.
    (A)~Example oblique coronal slice of the sacroiliac joints from the same participant,
    acquired with conventional STIR (left) and with MOSAIC, shown as the
    long-$\mathrm{TE}_{\mathrm{eff}}$ water-only image (middle) and the
    $\mathrm{T}_2$water map (right).
    (B)~Qualitative BMO conspicuity scores for STIR and MOSAIC, graded on a 4-point
    scale from 1 (severe loss of conspicuity) to 4 (clearly visible). Markers show the median and whiskers the
    interquartile range.
    (C)~Paired oedema contrast-to-noise ratio measurements. Each point represents one participant, and grey lines join measurements from the same
    patient and black bars show the mean. 
    (D)~Segmented BMO volume on MOSAIC against STIR. The dashed line is the line of identity; points above it indicate a larger
    segmented volume on MOSAIC. 
    Marker shape in (C) and (D) indicates the scanner: Siemens Magnetom Vida
    ($n = 3$), Siemens Avanto Fit ($n = 2$) and Philips Achieva dStream ($n = 5$).
    STIR, short tau inversion recovery; $\mathrm{TE}_{\mathrm{eff}}$, effective echo
    time; IQR, interquartile range; CNR, contrast-to-noise ratio.}
    \label{fig:bmoInVivo}
\end{figure}

Ten participants had bone marrow oedema. The median [IQR] qualitative oedema
conspicuity score was 4.00 [3.50--4.00] for MOSAIC and 3.25 [3.00--3.88] for STIR
(Figure \ref{fig:bmoInVivo}). MOSAIC scored higher in 7 of 10 participants, equal in 2 participants and lower in 1 participant. For the quantitative assessment, the volume-weighted 
$\mathrm{CNR}_{\mathrm{oedema}}$ was higher in  $\mathrm{T}_2$water than on STIR in 7 of 10
participants, and higher in 
long-$\mathrm{TE}_{\mathrm{eff}}$ water-only vs STIR in 6 of 10 participants. Segmented oedema volume was larger on MOSAIC than on STIR in all 10 participants (median 760 vs 188~mm$^3$), on all scanner models (Siemens Magnetom Vida ($n = 3$), Siemens Avanto Fit ($n = 2$) and Philips Achieva dStream ($n = 5$)).

\subsubsection{Fat metaplasia detection}

\begin{figure}
    \centering
    \makebox[\linewidth][c]{%
  \includegraphics[width=1.1\linewidth]{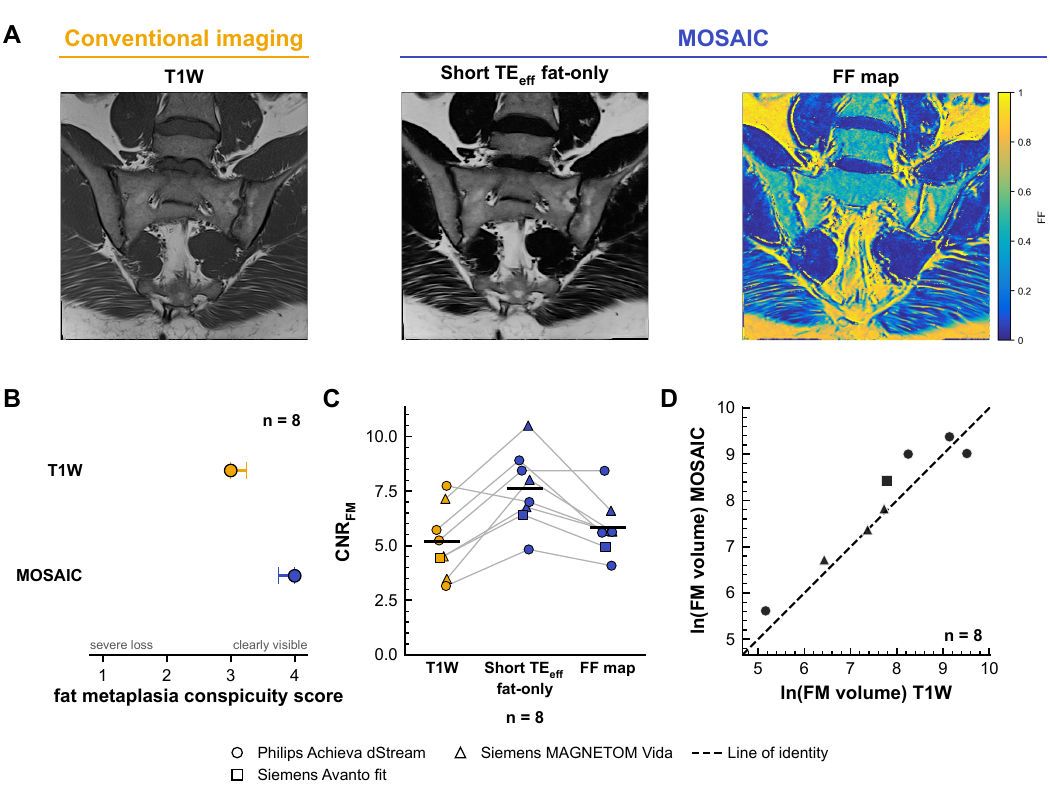}%
  }
    \caption{\textbf{Detection of fat metaplasia: MOSAIC vs conventional imaging.} Representative slices demonstrate a halo of fat metaplasia on the sacral side of the left sacro-iliac joint, more conspicuous on the MOSAIC series. 
    }
    \label{fig:fatInVivo}
\end{figure}

Eight participants had fat metaplasia. The median [IQR] qualitative fat metaplasia
conspicuity score was 4.00 [3.75--4.00] for MOSAIC and 3.00 [3.00--3.25] for conventional
$\mathrm{T}_1$w images; Figure \ref{fig:fatInVivo}). 
MOSAIC scored higher in 5 of 8
participants, equal in 2 participants and lower in 1 participant. For the quantitative
assessment, $\mathrm{CNR}_{\mathrm{FM}}$ was higher on short-$\mathrm{TE}_{\mathrm{eff}}$
fat-only images than on $\mathrm{T}_1$w images in 7 of 8 participants, and higher on FF maps
than on $\mathrm{T}_1$w images in 5 of 8 participants. Segmented fat metaplasia volume was
larger on MOSAIC than on $\mathrm{T}_1$w images in 7 of 8 participants (median 3538 vs
2333~mm$^3$).

\subsubsection{Illustration of quantitative tissue phenotyping}

\begin{figure}[]
    \centering
    \makebox[\linewidth][c]{%
  \includegraphics[width=1.1\linewidth]{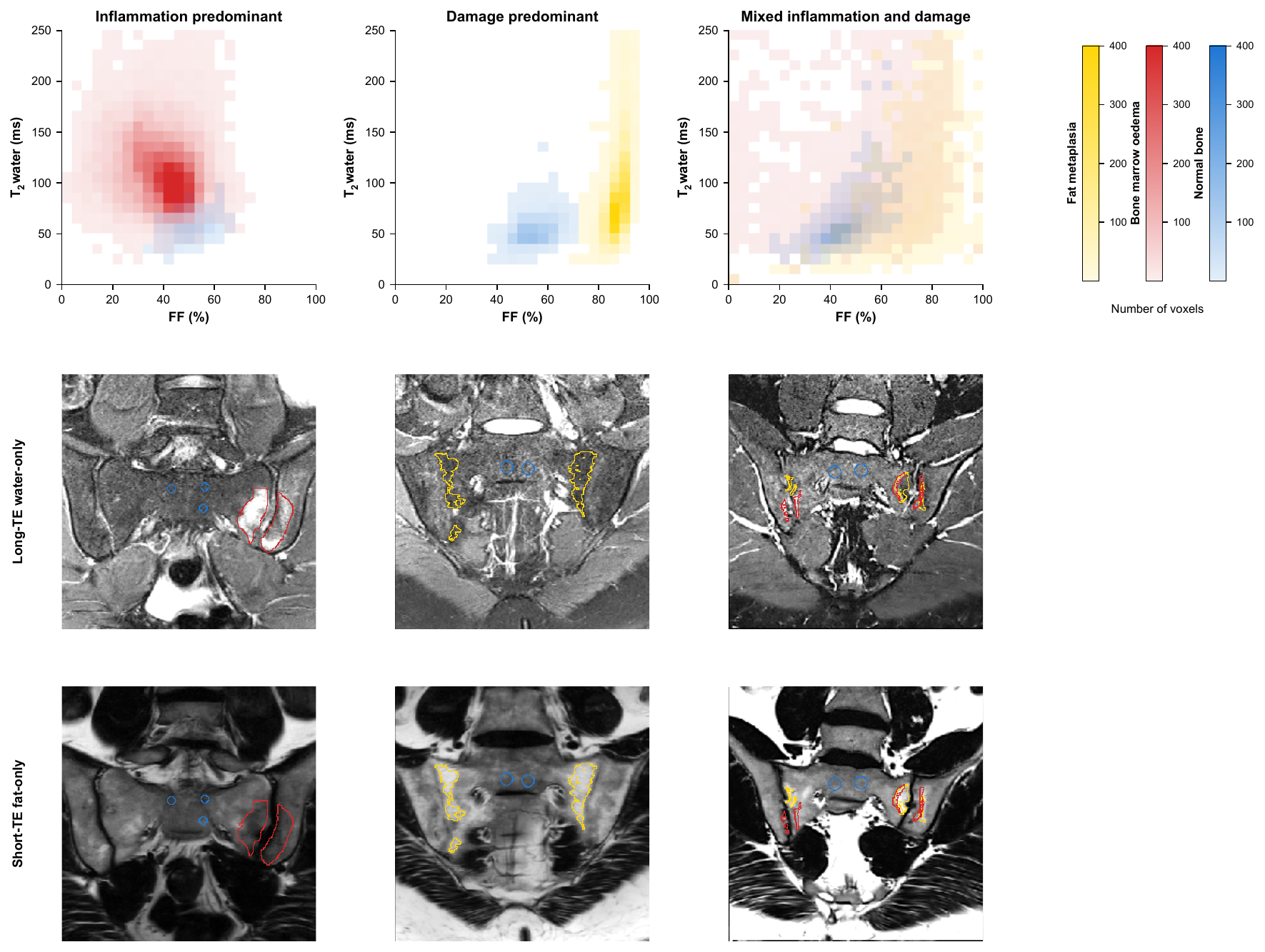}%
  }
    \caption{\textbf{Two-parameter histograms showing the distribution of fat fraction (FF) and $T_{2water}$ within regions of bone marrow oedema, fat metaplasia lesions and normal bone of the sacroiliac joint in
    three patients.} Colour indicates the number of
    voxels per bin, and a mix of colours e.g. orange colour in the top right graph indicates this quantitative property contains both segmented bone marrow oedema and fat metaplasia voxels.  Second and third row: example representative ROI placement from which the histogram is derived, red outline - segmented bone marrow oedema, yellow outline - segmented fat metaplasia, blue outline - segmented normal bone marrow.}
    \label{fig:ff_t2_heatmaps}
\end{figure}

Three patient histograms are shown in Figure~\ref{fig:ff_t2_heatmaps} illustrating inflammation-predominant disease, damage-predominant disease and mixed inflammation and damage. Of particular interest are voxels with both a high $T_{2water}$ and high FF, which may indicate coexisting inflammation and structural damage that conventional imaging could fail to detect. There were 308 matched voxels that were segmented for both BMO and FM for the `mixed inflammation and damage' patient (third column, Figure~\ref{fig:ff_t2_heatmaps}), indicating coexisting inflammation and damage.


\subsection{Feasibility of multicentre implementation - external  cohort}

MOSAIC was successfully implemented at all eight participating sites, with all scanners passing central qualification based on phantom imaging. Acquisition of patient images demonstrated the feasibility of incorporating MOSAIC into imaging protocols across all participating sites, and over 100 patients have been scanned to date. No substantial technical issues precluding the use of MOSAIC were identified during ongoing review of patient images.




\section{Discussion}
In this work, we describe a clinically deployable multiparametric CSE-MRI approach, referred to as MOSAIC, that enables separate assessment of both inflammation and damage. Building on previous work by Gollifer et al. \cite{Gollifer}, it achieves this in a clinically-feasible timeframe and without the need for specialist sequences, reducing barriers to deployment in multicentre practice and clinical trials. Furthermore, MOSAIC bridges the gap between qualitative and quantitative approaches to inflammation imaging, providing both clinically familiar and interpretable qualitative images as well as adding quantitative tissue assessment. The ability of the framework to capture both inflammation and damage, and to incorporate mu;tiple image types, suggests potential advantages in a variety of both clinical and research settings, for axSpA and potentially a range of other inflammatory diseases. 

Conventional TSE Dixon methods improve fat suppression and provide high-quality water-only images for oedema-sensitive assessment, but remain primarily qualitative. On the other hand, methods such as IDEAL-CPMG \cite{IDEALCPMG,IDEALCPMG_NMRBiomed} and EPG-based methods enable estimation of $T_{2\mathrm{water}}$ and $T_{2\mathrm{fat}}$ \cite{Marty2016SimultaneousCompensation,Keene2020T2Algorithms,Santini2021FastMRI,Barbieri2024AAcquisitions}, but are not widely available and are challenging to implement in multisite studies. MOSAIC enables generation of both qualitative and quantitative contrasts, combining the practical advantages of conventional Dixon-based imaging with the ability to characterise underlying tissue properties. Furthermore, the MOSAIC method provides contrast analogous to conventional imaging, while providing additional, physically interpretable contrast which is understandable and intuitive to radiologists. Crucially, the higher signal-to-noise ratio and explicit separation of water and fat components may improve visualisation and aid in distinguishing overlapping disease processes. By isolating the water signal while reducing confounding fat contribution, the approach may improve sensitivity to subtle increases in tissue water content in regions with structural damage, such as fat metaplasia, sclerosis or erosion, and with physiological bone marrow variations.

The performance of MOSAIC was evaluated in 28 patients imaged using the optimised acquisition within routine clinical workflows. Our results show that  MOSAIC improved qualitative conspicuity and CNR, as well as improving diagnostic confidence in a subset of cases, for both bone marrow oedema and fat metaplasia. These results support the hypothesis that the proposed approach can better isolate inflammatory lesions and fat metaplasia against a complex background of structural damage and physiological bone marrow variations. Although this study was not designed to formally assess diagnostic accuracy or clinical outcomes, these observations provide initial evidence that the proposed framework can be applied \textit{in vivo} and could offer added value in the radiological assessment of axSpA, with clear potential for application to other inflammatory diseases.

Phantom experiments demonstrated that the absolute errors in $T_{2\mathrm{water}}$ estimates introduced by the acquisition simplifications were small relative to the magnitude of changes typically observed in disease states, particularly within the range of $T_{2\mathrm{water}}$ values relevant to the target tissues examined here. Importantly, the method retained its ability to disentangle changes in fat content and water properties. This is a central feature of the MOSAIC framework: in tissues undergoing multiple concurrent pathological changes, the ability to distinguish different components of tissue alteration may be more important than achieving high absolute accuracy in individual parameter estimates. The complementary nature of these parameters was also demonstrated in vivo, with regions of elevated water $T_2$ identified in the absence of appreciable alterations in fat fraction. These observations illustrate the additional information afforded by multiparametric tissue characterisation and support the rationale for assessing these tissue properties separately.

The advances in bone marrow characterisation demonstrated in the present study provide a route towards addressing important unresolved challenges in the MRI assessment of axSpA, including the differentiation of inflammatory lesions from signal abnormalities associated with physiological mechanical stress and skeletal immaturity. Whilst bone marrow oedema is not itself specific to inflammatory disease, the combination of increased sensitivity and improved characterisation of both oedema and structural damage afforded by MOSAIC may enable improved diagnostic discrimination. In particular, the extent and spatial distribution of oedema, quantitative MRI-derived tissue properties, and the relationship between oedema and structural changes such as fat metaplasia may provide complementary diagnostic information and enable the identification of distinct quantitative imaging signatures of disease. The successful multicentre implementation demonstrated in the present study provides a foundation for investigating these signatures in large, clinically representative populations, through both conventional statistical approaches and the development of AI-based methods.

An important feature of the MOSAIC framework is its focus on generalisable implementation. By defining acquisition parameter ranges a priori and allowing individual scanners to be configured within these constraints, the approach facilitates deployment across imaging platforms. Importantly, the feasibility of this approach was demonstrated through successful implementation across eight sites in an external multicentre cohort, with all scanners passing central qualification and more than 100 patients imaged to date. The use of predefined parameter specifications, centralised scanner qualification and ongoing monitoring of patient images provides a practical framework for maintaining protocol compliance across participating sites. This contrasts with many prior implementations of quantitative methods, which rely on highly specific acquisition settings and may be difficult to translate into multicentre studies or routine clinical practice.

Several limitations should be acknowledged. The internal evaluation was performed in a relatively small cohort and was designed to assess imaging performance rather than diagnostic accuracy. Furthermore, whilst the phantom experiments demonstrated the ability of MOSAIC to distinguish changes in tissue properties, absolute parameter estimates remain subject to the assumptions and simplifications of the acquisition and signal model. The derived fat fraction should not be considered equivalent to proton density fat fraction. Although successful implementation across multiple imaging sites demonstrates the practical feasibility of the framework, quantitative reproducibility across scanners and imaging platforms remains to be formally established. These considerations could help to direct future research.


\section{Conclusion}
We propose MOSAIC, a clinically deployable multiparametric CSE-MRI framework that integrates both qualitative and quantitative assessment, and provides separated assessment of both inflammation and damage. Compared to conventional imaging, the approach adds quantitative interpretability while achieving similar acquisition times and spatial coverage, and may enable better isolation and characterisation of inflammation and damage in axSpA and other inflammatory diseases. The MOSAIC framework can be implemented on any modern scanner and provides a foundation for future studies and clinical practice.

\section*{Acknowledgements}
We thank the imaging team at University College Hospital for their support with protocol implementation and image acquisition. We also thank the UCH rheumatology clinicians and research teams who supported patient identification, recruitment and clinical assessment, and the IDEAL team who contributed to protocol setup. Only preliminary results from the IDEAL protocol setup are described in this manuscript, and we plan a subsequent fuller description of the results of this implementation. We are grateful to all participants who contributed to this study. We intend to make the code for the MOSAIC pipeline available in a subsequent version; please contact the authors and/or UCL Ventures for more information. 

\section*{Funding}
This work was supported by the National Institute for Health and Care Research: an Academic Clinical Fellowship for KJB, and an Advanced Fellowship (NIHR305369, co-funded by the Rosetrees Trust) and personal support and grants awarded by the NIHR UCLH Biomedical Research Centre (BRC1121/HEI/TB/110410 and BRC1185/III/TB/101350) for TJPB. 

\bibliographystyle{vancouver}
\bibliography{refsManual,refsTim,refsKat}

\end{document}